\documentclass[conference]{IEEEtran}
\IEEEoverridecommandlockouts
\usepackage{amsmath,amssymb,amsfonts}
\usepackage{algorithm}
\usepackage{algpseudocode}
\usepackage{graphicx}
\usepackage{textcomp}
\usepackage{xcolor}
\usepackage{url}
\usepackage{soul}
\usepackage{balance}
\usepackage{booktabs}
\usepackage{moresize}
\usepackage[nolist]{acronym}
\usepackage{tikz}
\usepackage{balance}
\usepackage{adjustbox}

\usepackage{array}
\newcolumntype{P}[1]{>{\centering\arraybackslash}p{#1}}

\makeatletter

\newcommand{\MYheader}{}
\newcommand{\MYcopyrigth}{This work has been submitted to the IEEE for possible publication. Copyright may be transferred without notice, after which this version may no longer be accessible.}
\def\ps@headings{%
	\def\@oddhead{}
	\def\@evenhead{}
	\def\@oddfoot{}%
	\def\@evenfoot{}}
\def\ps@IEEEtitlepagestyle{%
	\def\@oddhead{\hfill\MYheader\hfill}
	\def\@evenhead{\hfill\MYheader\hfill}
	\def\@oddfoot{\footnotesize\MYcopyrigth}%
	\def\@evenfoot{\footnotesize\MYcopyrigth}
    }
\makeatother
\def\BibTeX{{\rm B\kern-.05em{\sc i\kern-.025em b}\kern-.08em
    T\kern-.1667em\lower.7ex\hbox{E}\kern-.125emX}}

\usepackage[backend=biber,bibstyle=ieee,citestyle=numeric-comp,  sortcites=true,isbn=false, doi=false, url=false,mincitenames=1, maxcitenames=2,minbibnames=1,maxbibnames=3,hyperref=false]{biblatex}
\renewcommand*{\bibfont}{\footnotesize}

\usepackage{xcolor,
colortbl}
\definecolor{LGray}{rgb}{0.95,0.95,0.95}

\usepackage{lipsum}
\usepackage{siunitx}

\begin{document}
\DeclareSIUnit{\belmilliwatt}{Bm}
\DeclareSIUnit{\decibelm}{\deci\belmilliwatt}

\title{UVIndoorLoc-RTT\&RSSI: A New Multi-Scenario Dataset for Wi-Fi Fine Time Measurements\\ Indoor Localization Problems\thanks {Corresponding author: J.~Torres-Sospedra (\texttt{Joaquin.Torres@uv.es}).}%
\thanks{
Authors acknowledge funding from Generalitat Valenciana (CIDEXG/2023/17, Conselleria d’Educació, Universitats i Ocupació), and MICIU/AEI/10.13039/501100011033 with project PID2025-168024OB-C42.}
}

\author{

\IEEEauthorblockN{Miguel Matey-Sanz\IEEEauthorrefmark{2}, Sara Martín-Frechina\IEEEauthorrefmark{2}, Juan Carlos Santamaría-Pedrón\IEEEauthorrefmark{2}, 
Ignacio  Miralles\IEEEauthorrefmark{2}, Esther Dura
\IEEEauthorrefmark{2},\\ 
Jose M. Claver\IEEEauthorrefmark{2}, Raul Montoliu\IEEEauthorrefmark{1}, Antoni Pérez-Navarro\IEEEauthorrefmark{4}\textsuperscript{,}\IEEEauthorrefmark{5} and Joaquín Torres-Sospedra\IEEEauthorrefmark{2}\textsuperscript{,}\IEEEauthorrefmark{3}}

\IEEEauthorblockA{
\IEEEauthorrefmark{2}\textit{Departament d'Informàtica}, \textit{Universitat de València}, Campus de Burjassot, 46100 Burjassot, Spain}
\IEEEauthorblockA{\IEEEauthorrefmark{3}\textit{Valencian Graduate School and Research Network of Artificial Intelligence}, València, Spain}
\IEEEauthorblockA{\IEEEauthorrefmark{1}\textit{Institute of New Imaging Technologies}, \textit{Universitat Jaume I}, 12006 Castellón, Spain}
\IEEEauthorblockA{\IEEEauthorrefmark{4}\textit{Faculty of Computer Sciences, Multimedia and Telecomm.}, \textit{Universitat Oberta de Catalunya}, 08018 Barcelona, Spain}
\IEEEauthorblockA{\IEEEauthorrefmark{5}\textit{Escola Universitària Salesiana de Sarrià}, Passeig de Sant Joan Bosco,  74, 08017, Barcelona, Spain}}

\maketitle

\ifx\mycmd\undefined
    \maketitle
\else
    \begin{figure*}
    \centering
    \huge{UJIIndoorLoc Dataset:\\ A Retrospective Analysis after 10 Years of Usage}\\
    {\ }\\
    \huge{Version 1.05}\\
    \normalsize{May 1st, 2024}\\
    \ \\
    \includegraphics[trim={5px 5px 5px 5px},clip,width=1\textwidth]{birthday.jpeg}\\
    {\ }\\\
    \normalsize{\emph{Drafted by: J. Torres-Sospedra}}\\
    \normalsize{\emph{Revised by: R. Montoliu Colas (May 1st)}}\\
    \normalsize{\emph{Revised by: A. Pérez-Navarro (May 7th)}}\\    
    \end{figure*}
    \clearpage
    \maketitle
\fi

\begin{abstract}
Indoor localization remains a fundamental challenge in mobile computing, yet the huge progress in the last years is hindered by the lack of extensive shared benchmark datasets for fair comparison of state-of-the-art methods. To address this gap, we introduce a new publicly available Wi-Fi dataset, now for Fine Time Measurements and Round Trip Time, covering multiple scenarios. The dataset includes rich measurements collected using three devices, offering a comprehensive and diverse foundation for developing and benchmarking indoor localization techniques. Moreover, it serves as a basis for further releases including more environments, scenarios, and devices. As the largest dataset of its kind, it enables reproducible evaluation and accelerates research on RTT-based positioning considering multiple set-ups.
\end{abstract}

\begin{IEEEkeywords}
Wi-Fi; Fine Time Measurements; Round Trip Time; Trilateration; Fingerprinting; Datasets; Open Science
\end{IEEEkeywords}

\vspace{-6pt}
\section{Introduction}

Research has shifted from a closed model, where the implementation details and evaluation data were restricted, to a more open approach that allows readers to partially or fully reproduce published results. Some fields have drawn inspiration from machine learning, where standardized benchmarks and shared datasets enable the fair evaluation of algorithms. This was the case of, for instance, the UJIIndoorLoc dataset~\cite{torres2014ujiindoorloc}.

This dataset has been widely used not only by the indoor positioning community but also by the machine learning community to prove the generalization ability of proposed methods over different problems. Nowadays, this dataset is still a reference and the most cited work within IPIN conference. 

Nevertheless, UJIIndoorLoc contains only information about Wi-Fi \ac{rssi}, and despite its widespread use, \ac{rssi} based methods suffer from significant limitations in indoor environments. Signal variability due to multipath propagation, environmental dynamics, and device heterogeneity often leads to large errors in trilateration~\cite{luo2014characterization}. Fingerprinting improves robustness by leveraging empirical measurements, but requires surveys and updates~\cite{silva2021quantifying}.

Consequently, \ac{rssi}-based solutions are losing traction in favor of emerging technologies such as Bluetooth Low Energy, which supports Angle-of-Arrival (AoA) measurements from version 5.1 and Channel Sounding from version 6. Nevertheless, Wi-Fi remains widely adopted due to its pervasive dual role in communication and localization.

The IEEE 802.11-2016 standard (\texttt{IEEE 802.11mc}) introduced the \ac{ftm} protocol, enabling \ac{rtt} measurement and computation of ranging between devices and Wi-Fi access point. 
Unlike \ac{rssi}, \ac{rtt} is based on signal propagation time, offering greater stability~\cite{gentner2020wifi}. However, in practice, \ac{rtt} measurements remain affected by multipath, synchronization errors, \ac{nlos}, and hardware variability, necessitating error modeling to achieve reliable localization~\cite{ibrahim2018verification,choi2022enhanced,dong2022error,guo2019indoor,aggarwal2022wifi}.

A key limitation in this domain is the difficulty to find common benchmark datasets, making fair comparison across methods difficult due to non-reproducible experimental setups. Unlike in machine learning, where shared datasets enable standardized evaluation, this domain has lacked such a resource, with public datasets being scarce~\cite{dvorecki2020intel,feng_2024_11558192, feng_2024_11558792}. To address this gap, the \emph{UVIndoorLoc} dataset is introduced as the first Multi-Scenario, Multi-Device publicly available dataset, aiming to establish a common reference for consistent comparison of indoor localization methods for Wi-Fi \ac{rtt} including data beyond estimated ranging. Moreover, \emph{UVIndoorLoc} is conceived to not remain static and evolve over the time, covering new scenarios in further releases. The main contributions of this dataset can be summarized as follows:
\begin{enumerate}
    \item It covers a surface of approx. \SI{534}{\square\meter} including 3 scenarios: laboratory \& corridor, large meeting room and an auditorium with a raked seating, where floor is sloped and seat rows increase in height away from the stage.
    \item It presents the protocols to collect a technology agnostic dataset and present a use-case focusing on Wi-Fi \ac{rtt} and \ac{rssi}, labeling \ac{nlos} conditions.
    \item It provides metrics about the quality of ranging and results on fingerprinting-based 3D positioning.

\end{enumerate}

\clearpage

\section{Background and Related Work}

Wi-Fi 
\ac{rssi}-based fingerprinting via probe requests is a passive technique where monitors, such as smartphones, capture 802.11 management frames sent by devices searching for networks. Android allows to get a list of Wi-Fi access points that are visible from the device, along with their \ac{rssi}, using the Wi-Fi scanning capabilities provided by the WifiManager. However this procedure gives a new fresh fingerprint every \SI{2}{\second}--\SI{5}{\second} depending on the number of Wi-Fi channels scanned. 

\begin{figure}[!hbt]
\centering
\includegraphics[trim={0.6cm 0.8cm 0.8cm 1cm},clip,width=0.75\linewidth]{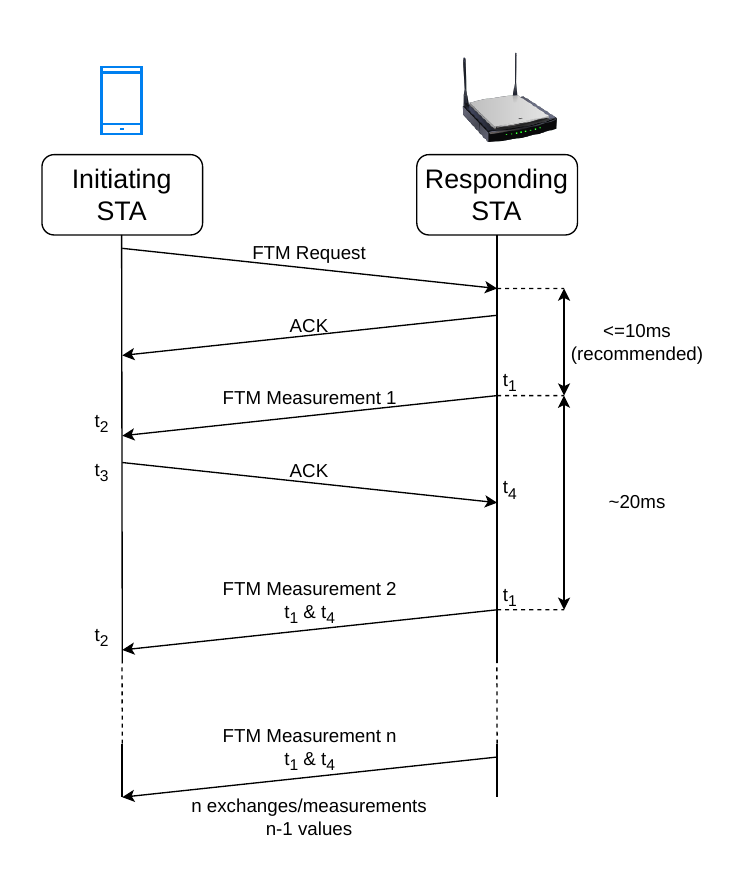}
\caption{FTM-based message exchange for \ac{rtt} estimation.}
\label{fig:rtt}
\end{figure}

Conversely, the \ac{rtt} ranging procedure is initiated when a device transmits an FTM request to a Wi-Fi \ac{ap}. Upon acceptance, the \ac{ap} replies with an acknowledgment, after which a sequence of \ac{ftm} frames and corresponding acknowledgments is exchanged between both entities. During this process, transmission and reception timestamps are recorded at both the device and the \ac{ap}, enabling \ac{rtt} estimation based on multiple message exchanges. Fig.~\ref{fig:rtt} depicts the overall \ac{ftm} exchange sequence.

The \acf{rtt} is computed from the recorded timestamps as:
\begin{equation}
\ac{rtt} = (t_4 - t_1) - (t_3 - t_2),
\end{equation}
which compensates for the processing delay at the \ac{ap}. The corresponding distance estimate is then obtained by:
\begin{equation}
d = \frac{\ac{rtt}}{2} \cdot c,
\end{equation}
where $c$ denotes the speed of light.

Another major advantage of \ac{ftm}/\ac{rtt} is the sampling frequency in Android devices, being the period between measurements of around \SI{100}{\milli\second} for \ac{rtt}, but reaching values close to \SI{4600}{\milli\second} for \ac{rssi}. However, compatibility is reduced, as fewer smartphones and Wi-Fi \acp{ap} are \ac{ftm}-ready.

\textcite{martin2022improving} conducted an indoor measurement campaign in an auditorium with strong multipath but mainly \ac{los} conditions. The setup included a Google Pixel 3a smartphone and eight IEEE 802.11mc-compatible access points (Google WiFi and Linksys Velop) arranged symmetrically. Measurements were collected at 25 reference points arranged in a \SI{5}{\meter}$\times$\SI{5}{\meter} grid to build a fingerprint database, with $20\%$ reserved for testing machine learning classifiers using both \ac{rtt} and \ac{rssi}.

\textcite{orfanos2023testing} evaluated Wi-Fi \ac{rtt} for personal mobility in indoor experiments conducted in a corridor (1D) and a lobby–corridor area (2D). The setup used RTT-enabled Compulab WILD access points (3 in 1D and 5 in 2D) and Android smartphones, mainly a Google Pixel 3a XL and a Xiaomi Redmi Note 9 Pro. Reference points were divided into correction points (CPs) and validation points (VPs): 53 points in 1D (43 CPs, 10 VPs) and 18 points in 2D (14 CPs, 4 VPs), with measurements collected in four orientations.

\textcite{raja2023wifib} investigated Wi-Fi \ac{rtt} in static and dynamic pedestrian scenarios under multipath and \ac{nlos} conditions in corridors and open areas. Experiments used \ac{rtt}-capable Android smartphones and several IEEE 802.11mc-compatible access points, combined with inertial sensors for pedestrian dead reckoning during motion experiments. Information about devices was not provided.

\textcite{feng2023wifi} evaluated Wi-Fi \ac{rtt} in three indoor environments: a university building floor (\SI{92}{\meter}$\times$\SI{15}{\meter}), an office (\SI{5.5}{\meter}$\times$\SI{4.5}{\meter}), and an apartment (\SI{7.7}{\meter}$\times$\SI{9.4}{\meter}). Measurements were collected using LG G8X ThinQ (LG) and 13 \ac{rtt}-enabled Google WiFi access points. They limited data collection to one device as it was the most reliable one after evaluating the stability of LG G8X ThinQ, Google Pixel 3, and Nokia 8.5 5 G. The fingerprint dataset included 642 reference points in the building floor, 37 in the office, and 110 in the apartment, each with 120 samples containing \ac{rtt} and \ac{rssi}. The public release of the dataset contains training and testing partitions~\cite{feng_2024_11558192}, and follow-up works have been recently published \cite{feng2024wi,feng2026robust} using the same and follow-up datasets. 

\textcite{sun2024smartphone} conducted experiments on the second floor of a building covering an area of \SI{24.75}{\meter}$\times$\SI{27.4}{\meter} under typical \ac{nlos} conditions. Eight RTT-enabled access points (Compulab fitlet2) were installed outside the floor, while a Google Pixel 3 smartphone collected Wi-Fi \ac{rtt}, \ac{rssi} and IMU data. The fingerprint database contained 1756 interpolated grid reference points derived from 10 surveyed ground-truth points, and evaluation involved repeated walking trajectories. 

\textcite{jurdi2024whereartthou} proposed WhereArtThou, a Wi-Fi \ac{rtt} positioning system tested in two office spaces and an exhibition room. The system used Android smartphones (Samsung Galaxy S20, S21 Ultra, S23, and XCover6 Pro) and \acp{ap} (Google WiFi, Nest WiFi, and Aruba A515). Positioning relied on \ac{rtt} measurements from up-to-six \acp{ap} and IMU data.



Unfortunately, most works do not release their datasets, and the few public ones \cite{feng_2024_11558192} lack multi-device measurements, limiting progress in this area. We address this gap by publishing a multi-device dataset with similar hardware and scenarios.

\section{UVIndoorLoc Dataset}

This section provides the full description of the \emph{UVIndoorLoc}. First, we detail the scenarios and the measurement protocol to enable full reproducibility with other technologies, as well as allowing to extend the dataset in new scenarios.

First, Section~\ref{sec:scenarios} provides details about the information published for each capture (i.e. for each sampled point or record). Second, Section~\ref{sec:protocol} describes the technology-agnostic protocol to collect the data.  

\subsection{Scenarios considered}
\label{sec:scenarios}

\begin{figure}[!hbt]
    \centering
    \tabcolsep 0pt
    
    \includegraphics[width=0.90\linewidth]{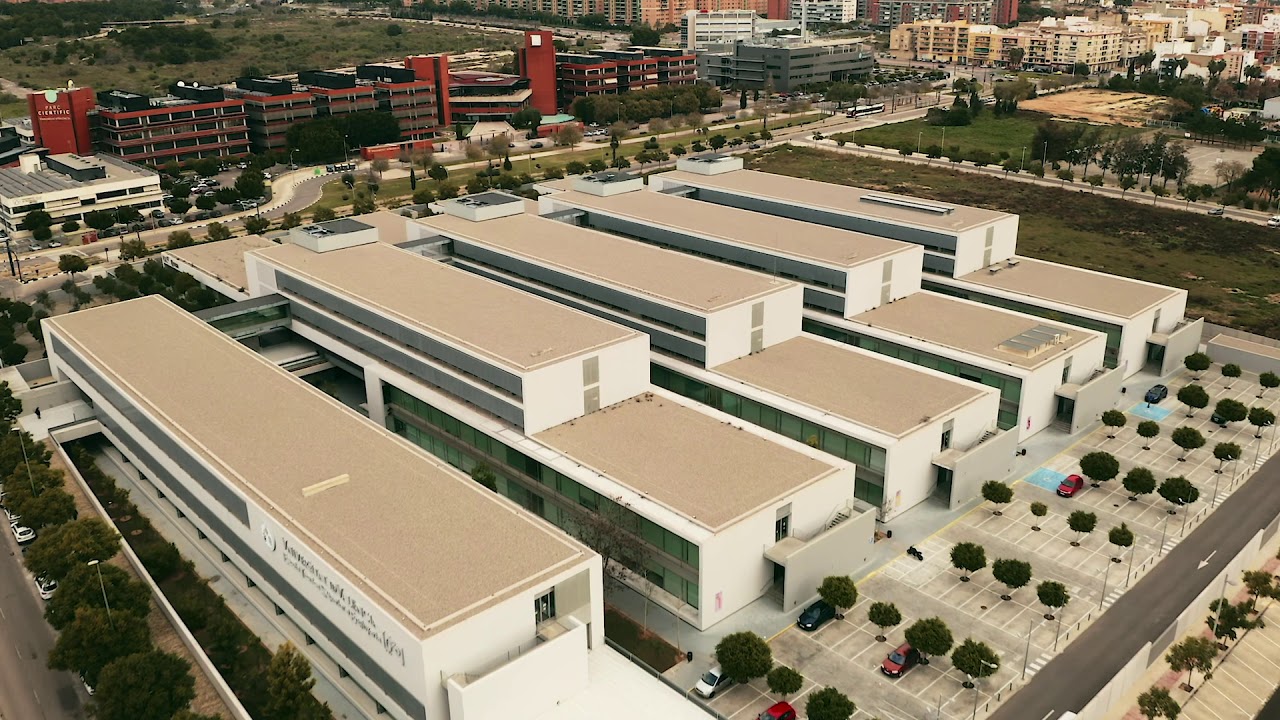}\\
    
    \caption{Aerial view of ETSE - University of Valencia}
    \label{fig:etse}
\end{figure}

The current version of the dataset spans over three different scenarios located at the School of Engineering (Escola Tècnica Superior d\textquotesingle Enginyeria, ETSE) of Universitat de València (see aerial view in Fig.~\ref{fig:etse}). The building is composed of 5 interconnected independent blocks, one block with 3 floors (block 0, most left in fig) and four blocks with 4 floors (blocks 1--4). 

In every scenario, two different sets of reference locations have been set. First, locations for training have been drawn, which are useful for system calibration or generating a kind of radio-map similar to \ac{rssi}-based fingerprinting. Second, locations for testing are necessary for independent evaluation.

The reference locations for training follow as much as possible a squared or zig-zag grid distribution, depending on the location. At least two orientations for the receiver have been considered for the training data, alternating orientations in the grid rows.  For evaluation, reference locations and receiver orientations were both assigned randomly. 
All the locations were measured with a laser range measurement tool, relative to a scenario-specific origin of coordinates (0,0).

Data for evaluation have been collected twice: one immediately after collecting training data and the other after one or more days. This is more realistic and enables the research community to assess the degradation of data quality over time.

All the locations have been documented and marked on the floor, enabling their use for further experiments and to asses the robustness over the time. In addition, this approach enables to use the scenarios for multi-technology evaluation.

\subsubsection{Scenario 1: Laboratory \& Long Corridor}

The first scenario considers a research laboratory and the corridor it provides access to as depicted in Fig.~\ref{fig:scenarios}(a).

The laboratory is around $9.02\times6.57$  (\SI{59.26}{\metre\squared}) and can host 
10 people, and it can be considered a regular small-medium scenario for evaluating positioning systems. In contrast, the corridor is around \SI{62.61}{\meter} long and \SI{2.16}{\meter} wide  (\SI{135.23}{\metre\squared}), presenting a challenging setup for \ac{rf}-based solutions.  

This scenario could be further divided into 2 separate subscenarios if needed, \emph{Scenario 1a: Laboratory} and \emph{Scenario 1b: Corridor}. For instance, to analyze separately the behavior of the indoor positioning systems on them or to evaluate the feasibility of some technologies in narrow corridors.

\subsubsection{Scenario 2: Large Meeting Room}

The Large Meeting Room (\emph{Sala de Juntas}) is around $18.25 \times 8.38$ (\SI{152.93}{\metre\squared}) and can host up to 50 people, and it can be considered a regular medium-large scenario for evaluating positioning systems. The narrow corridor adjacent to it, $18.25 \times 1.88$ (\SI{34.31}{\metre\squared}), is also included. This scenario is depicted in Fig.~\ref{fig:scenarios}(b).

\subsubsection{Scenario 3: Auditorium}

\begin{figure*}[!hbt]
    \centering
    \includegraphics[width=0.9\linewidth, trim={0.8cm 1.5cm 0.5cm 1.5cm}, clip]{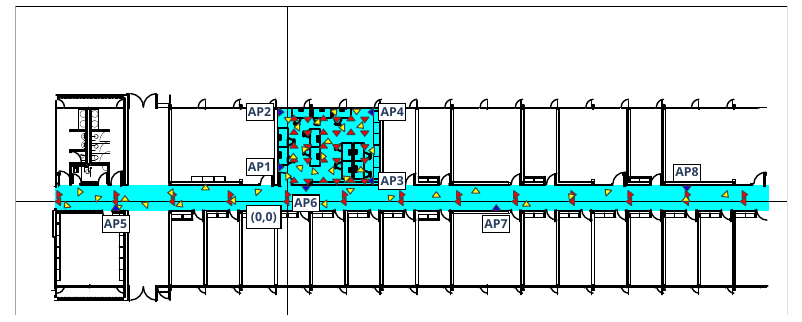}\\(a) Scenario 1: Laboratory (\SI{9.02}{\meter}$\times$\SI{6.57}{\meter}) 
    \& Long Corridor (\SI{62.61}{\meter}$\times$\SI{2.16}{\meter})
    \\{\ }\\
    \begin{tabular}{P{5.5cm}P{5.5cm}c}
    \tabcolsep 0pt
         \includegraphics[width=0.85\linewidth, trim={0.9cm 1pt 0.5cm 1pt}, clip]{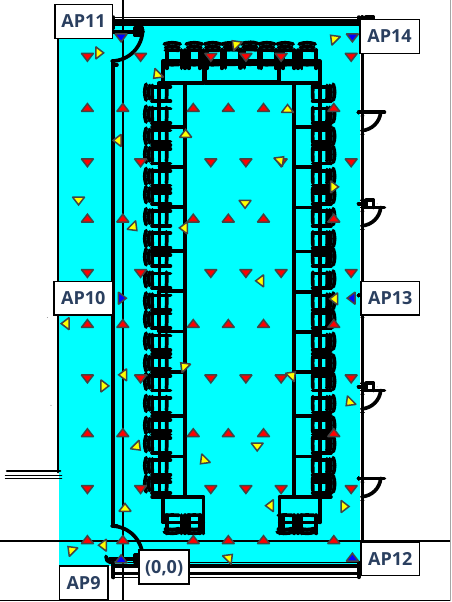}& \includegraphics[width=0.9\linewidth, trim={0.25pt 1.3cm 5.8pt 1.6cm}, clip]{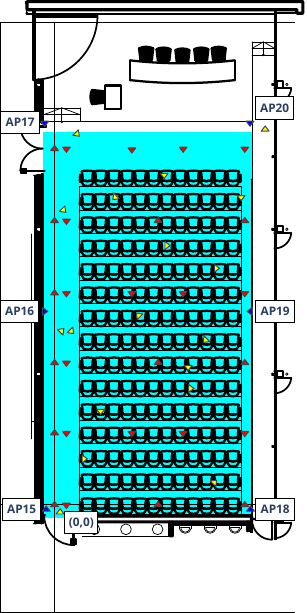}&
        \includegraphics[width=0.28\linewidth, trim={1cm 0 0 0}, clip]{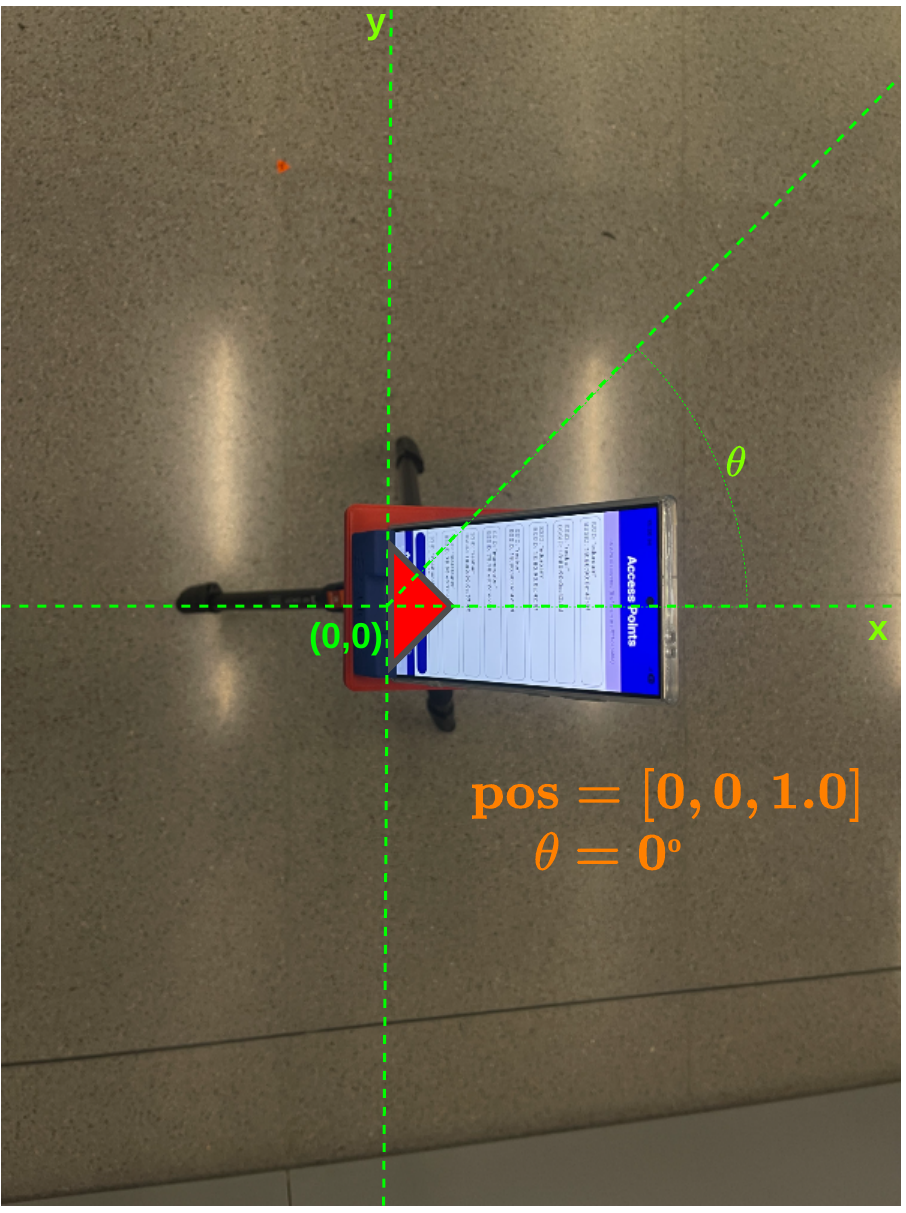}
         \\
        (b) Scenario 2: Large Meeting Room (\SI{18.25}{\meter} $\times$ \SI{10.26}{\meter})
        
        & (c) Scenario 3: Auditorium \newline (\SI{16.38}{\meter} $\times$ \SI{9.29}{\meter}) & (d) Receiver setup \\
    \end{tabular}
    \caption{RTT Deployment in the three scenarios: Location and orientation of the APs (blue) and Reference Locations (red for training and yellow for evaluation locations); and receiver setup. Triangle direction indicates where the smartphone camera (or a potential user carrying the smartphone) is facing (see (d)).}
    \label{fig:deployments}
    \label{fig:scenarios}
\end{figure*}

The Auditorium (\emph{Saló de Graus Joan Pelechano})  is around $21.37 \times 9.89$  (\SI{211.34}{\metre\squared}) and can host up to 180 people. It can be considered a regular medium-large scenario for evaluating positioning systems. The scenario excludes the main stage, leaving an operational area of $16.38 \times 9.29$  (\SI{152.17}{\metre\squared}). This is scenario is depicted in Fig.~\ref{fig:scenarios}(c).

\subsection{Measurement protocol}
\label{sec:protocol}

As \emph{UVIndoorLoc} is intended to be technology agnostic, a common generic protocol for the measurements campaigns is needed.

First, the hardware required should be identified. For instance, in \ac{rf}-based positioning, it is needed to define the devices acting as emitters and receivers, as hardware diversity plays a relevant role in the accuracy. Also, devices performing the measurements and logging raw data have to be identified.  

Second, the origin of coordinates for the local coordinate system has to be selected in a way that all reference locations can be measured to the origin in both axes with a laser range measurement tool.  

Third, the location and orientation for the reference points, both for training and evaluation are selected, and anchors (if needed) are marked by placing stickers of the floor. In parallel, this should be documented in a paper to avoid any ambiguities during the process.

Finally, for measuring and sensing data, appropriate software is needed to collect all data for a predefined time window, e.g. \SI{1}{\minute}. Unless requiring an alternative setup, tripods will be used to place the emitter and receiver in the reference locations. The device on the tripod must be centered on the sticker. 

\subsection{Use case: UVIndoorLoc-RTT\&RSSI v01}

This work presents a use case for \emph{UVIndoorLoc} focusing on Wi-Fi \ac{rtt} using Android. The dataset also includes \ac{rssi} measurements as the Wi-Fi \ac{rtt} API allows gathering them.

This Section describes the relevant information to replicate this work in other scenarios. All the information corresponds to version 1 of the dataset, with further extensions planned for future releases in other scenarios and on different hardware.

\subsubsection{Hardware}

None of the \acp{ap} deployed at the building was \ac{ftm}-enabled, thus requiring a custom deployment of \acp{ap}. We thus used 8 Google Nest WiFi Pro as \ac{rtt}-enabled \acp{ap}. Given the limited number of \acp{ap}, we measured data independently at the different scenarios emulating we had a total of 20 \acp{ap}, thus we reused the \acp{ap} across the scenarios.

Wi-Fi \ac{rtt} measurements were collected using three Android smartphones placed on a \SI{0.8}{\meter} tripod: a Poco X3 Pro (model M2102J20SG, Android 12), a Google Pixel 10 (model GK2MP, Android 16) and a Samsung Galaxy S24 Ultra (model SM-S928B/DS, Android 16). We will refer to them as \texttt{POCO}, \texttt{GP10} and \texttt{S24U} from now on.

\subsubsection{Deployment}

For Scenario 1, a total of 8 \acp{ap} were deployed, with 4 of them placed on the corners of the laboratory and the other 4 equally distributed over the corridor in a zig-zag to avoid strong co-liniarity.  A total of 6 \acp{ap} were deployed in Scenarios 2 and 3. 
The following number of reference locations were selected:
\begin{itemize}
    \item Scenario 1: 54 (28 in lab. and 26 in corridor) training and 39 (18 in lab. and 21 in corridor) evaluation locations. 
    \item Scenario 2: 60 training and 30 evaluation locations.
    \item Scenario 3: 27 training and 18 evaluation locations.
\end{itemize}

Figure~\ref{fig:deployments} depicts the location and orientation of the \acp{ap} (blue triangles), training (red triangles) and evaluation locations (yellow triangles). Moreover, it shows the receiver's setup at a reference position located at the origin of coordinates with \SI{0}{\degree} orientation.

\begin{table*}[!hbt]
    \centering
    \tiny
    \tabcolsep 1pt
    \caption{Structure of the \texttt{CSV} files (data from \texttt{01\_training.csv})}
    \setlength{\aboverulesep}{0pt}
    \setlength{\belowrulesep}{0pt}
    \vspace{-6pt}
    \begin{adjustbox}{width=\textwidth,center}
    \begin{tabular}{lc|c|c|c|c|c|c|c|c|c|c|c|c|c|c|c|c|c|}
    \multicolumn{1}{l}{\texttt{col \#}}&\multicolumn{1}{c}{\texttt{[1-20]}}&
    \multicolumn{1}{c}{\texttt{[21-40]}}&
    \multicolumn{1}{c}{\texttt{[41-60]}}&
    \multicolumn{1}{c}{\texttt{[61-80]}}&
    \multicolumn{1}{c}{\texttt{[81-100]}}&
    \multicolumn{1}{c}{\texttt{[101]}}&
    \multicolumn{1}{c}{\texttt{[102]}}&
    \multicolumn{1}{c}{\texttt{[103]}}&
    \multicolumn{1}{c}{\texttt{[104]}}&
    \multicolumn{1}{c}{\texttt{[105]}}&
    \multicolumn{1}{c}{\texttt{[106]}}&
    \multicolumn{1}{c}{\texttt{[107]}}&
    \multicolumn{1}{c}{\texttt{[108]}}&
    \multicolumn{1}{c}{\texttt{[109]}}&
    \multicolumn{1}{c}{\texttt{[110-129]}}\\
    
   \cmidrule[0.8pt]{2-16}
   \texttt{1 header}&\multicolumn{1}{|c|}{\texttt{dist\_ap}}&
    \texttt{std\_ap}&
    \texttt{rssi\_ap}&
    \texttt{meas\_ap}&
    \texttt{nlos\_ap}&
    \texttt{x}&
    \texttt{y}&
    \texttt{z}&
    \texttt{orientation}&
    \texttt{location\_id}&
    \texttt{scenario}&
    \texttt{smartphone}&
    \texttt{timestamp\_start}&
    \texttt{delta\_start}&
    \texttt{timestamp\_end\_ap}\\
\cmidrule[0.4pt]{2-16}
    \texttt{2 1st meas.}&
    \multicolumn{1}{|c|}{\texttt{2958 ... -1000000}}&
    \texttt{461 ... 0}&
    \texttt{-63 ... -200}&
    \texttt{7 ... 0}&
    \texttt{0 ... -1}&
    \texttt{4.342}&
    \texttt{3.619}&
    \texttt{0.800}&
    \texttt{270}&
    \texttt{S01P066}&
    \texttt{S01}&
    \texttt{POCO}&
    \texttt{1774514645409}&
    \texttt{0}&
    \texttt{1774514645599 ... -1}\\
\cmidrule[0.8pt]{2-16}
    \end{tabular}
    \end{adjustbox} 
    \label{tab:placeholder}
\end{table*}

\subsubsection{Software}

Both devices ran WiFiRTTChecker, available on the Google Play Store\footnote{\url{https://play.google.com/store/apps/details?id=com.davidperez.tfgwifirtt}}.  
We used a modification of the version released in June 2025, and only some warning messages were removed.
The application allows customizing the sampling frequency and duration, which were set to \SI{10}{\hertz} (\SI{100}{\ms} intervals) and \SI{60}{\second}, respectively. Real sampling frequency depends on the device and Android version, which pose restrictions for battery saving (see the difference in collected samples in Table~\ref{tab:samples}). 

\subsubsection{Data collection}

As mentioned before, the device on the tripod must be centered on the sticker (see Fig.\ref{fig:deployments} (d)). Once placed, a Wi-Fi scan was performed to select the \ac{ftm}-enabled \acp{ap} visible from the reference point. After selecting the \acp{ap}, the \ac{rtt} measurements are performed for \SI{60}{\second} with a sampling frequency of approximately \SI{10}{\hertz}.

Finally, the measurements are stored using the following format \texttt{scenario\_phone\_point\_n.csv} for the filename, where $scenario$ is the scenario id, $phone$ stands for the device used to collect the measurements, $point$ refers to the reference location and $n$ is for the measurement session.

\subsubsection{Raw data format}

The raw measurements collected by the Android application include the following information:

\begin{itemize}
    \item Request Start Unix Timestamp: timestamp at which the ranging operation was requested.
    \item Request Completed Unix Timestamp: timestamp at which the ranging operation was completed.
    \item Time Since System Boot (\si{\milli\second}): time since boot at which the ranging operation was completed.
    \item Device: manufacturer and model.
    \item Android Version: Android OS version.
    \item AP MAC Address: physical address of the device whose distance measurement was requested, i.e., access points.
    \item Status: \texttt{0} or \texttt{1} for successful or unsuccessful measurements, respectively.
    \item Distance (\si{\milli\meter}): measured distance to the device specified by ``AP MAC Address''.
    \item Std Dev (\si{\milli\meter}): standard deviation of the measured distance to the device specified by ``AP Mac Address''.
    \item Attempted Measurements: number of attempted measurements (\textit{burst} size) used in the \ac{rtt} exchange.
    \item Successful Measurements: number of measurements used to calculate the distance and standard deviation.
    \item Bandwidth: the bandwidth used to transmit the \ac{rtt} frames. Only from Android 14.
    \item Frequency (\si{\mega\hertz}): frequency of the channel over which the measurement frames are sent. Only from Android 14.
    \item Average RSSI (\si{\decibelm}): average \ac{rssi} observed during the \ac{rtt} measurement.
\end{itemize}

\subsubsection{Dataset format}

The raw measurements were combined in a single dataset,  including a total of $244748$ samples, and distributed in three files (one for training --\texttt{01\_training.csv}, and two for testing in different days --\texttt{02\_test1.csv} and \texttt{02\_test2.csv}). Two additional files (\texttt{00\_aps.csv} and \texttt{00\_locations.csv}) are included with information regarding \acp{ap} and reference locations (\emph{id}, \emph{scenario}, \emph{x}, \emph{y}, \emph{z}, \emph{orientation}). Tables \ref{tab:placeholder} \& \ref{tab:samples} present the dataset format and the  number of samples, each containing:
\begin{itemize}
    \item \texttt{dist\_ap[1-20]}: average measured distance to each \ac{ap}. Missing value: \texttt{-1000000}.
    \item \texttt{std\_ap[1-20]}: standard deviation of the measured distance to each \ac{ap}. Missing value: \texttt{0}.
    \item \texttt{rssi\_ap[1-20]}: average \ac{rssi} of each \ac{ap}. Missing value: \texttt{-200}.
    \item \texttt{meas\_ap[1-20]}: number of measurements used to calculate the distance to each \ac{ap}. 
    \item \texttt{nlos\_ap[1-20]}: \texttt{0} for \ac{los}, \texttt{1} for partial \ac{nlos} (light obstacles),  \texttt{2} for full \ac{nlos} (walls). Missing value: \texttt{-1}.
    \item \texttt{x}, \texttt{y}, \texttt{z}: position's \textit{x}, \textit{y} and \textit{z} coordinates, respectively
    \item \texttt{orientation}: orientation (\unit{\degree}) of  smartphone (Fig.\ref{fig:deployments}(d)).
    \item \texttt{location\_id}: location id in \texttt{S[NN]P[T][MM]} format, where \texttt{[NN]} is the id of the scenario, \texttt{[T]} indicates the type of location (\texttt{0} for training, \texttt{1} for evaluation) and \texttt{[MM]} is the location number within scenario and type.
    \item \texttt{scenario}: id of the scenario (\texttt{S01}, \texttt{S02}, \texttt{S03}).
    \item \texttt{smartphone}: smartphone id (\texttt{POCO}, \texttt{GP10},  \texttt{S24U}).
    \item \texttt{timestamp\_start}: timestamp at which the ranging operation was requested.
    \item \texttt{delta\_start}: difference of \texttt{timestamp\_start} in consecutive samples measured in each location.
    \item \texttt{timestamp\_end\_ap[1-20]}: timestamp at which the ranging was completed for each \ac{ap}. Missing value: \texttt{-1}.
\end{itemize}

\vspace{-6pt}
\begin{table}[!hbt]
    \centering
    \caption{Number of collected samples per scenario and device.}
    \resizebox{.9\linewidth}{!}{\begin{tabular}{llcccc}
    \toprule
        \textbf{Scenario} & \textbf{Subset} & \textbf{\texttt{POCO}} & \textbf{\texttt{GP10}} & \textbf{\texttt{S24U}} & \textbf{Total} \\ \midrule
        Scenario 1 & Training   & \num{18383} & \num{5361} & \num{12231} & \num{35975}\\ \cmidrule(lr){2-5}
                   & Day 1 Test & \num{13316} & \num{3895} & \num{8803} & \num{26014} \\ \cmidrule(lr){2-5}
                   & Day 2 Test & \num{13574} & \num{3858} & \num{8742} & \num{26174} \\ \midrule
        Scenario 2 & Training   & \num{26944} & \num{7160} & \num{16719} & \num{50823} \\ \cmidrule(lr){2-5}
                   & Day 1 Test & \num{13292} & \num{3575} & \num{8328} & \num{25195} \\ \cmidrule(lr){2-5}
                   & Day 2 Test & \num{14972} & \num{3587} & \num{8387} & \num{26946} \\ \midrule
        Scenario 3 & Training   & \num{12416} & \num{3215} & \num{7256} & \num{22887} \\ \cmidrule(lr){2-5}
                   & Day 1 Test &  \num{8285} & \num{2199} & \num{5005} & \num{15489} \\ \cmidrule(lr){2-5}
                   & Day 2 Test &  \num{8067} & \num{2155} & \num{5023} & \num{15245} \\ \midrule
        All & & & & & \textbf{\num{244748}} \\
    \bottomrule
    \end{tabular}}
    \label{tab:samples}
\end{table}
\vspace{-6pt}

\section{Baselines for UVIndoorLoc-RTT\&RSSI}

We present two baselines, one for 1D ranging using the distances provided by Android, and the other for 3D positioning using \ac{rtt}-based fingerprinting with the 1-NN (Nearest Neighbor) method and the full training set. Both baselines rely only on \ac{rtt} as \ac{ftm} is more precise than signal strength.


Both baselines merge the two testing sets in a single test set, using columns 01--20 as input. For 1D ranging, the error uses the distance between the actual position (cols 101--103) and the corresponding AP position listed in \texttt{00\_aps.csv} as ground truth. For 3D positioning, the error is the difference between estimated (1NN) and actual positions (cols 101--103), and the height of APs and reference points correspond with the \textit{z} coordinate in the \texttt{CSV} files.

\begin{figure}[!hbt]
    \centering
    \includegraphics[trim={5.116cm, 9.38cm, 5.625cm, 9.703cm},clip,width=0.44\linewidth]{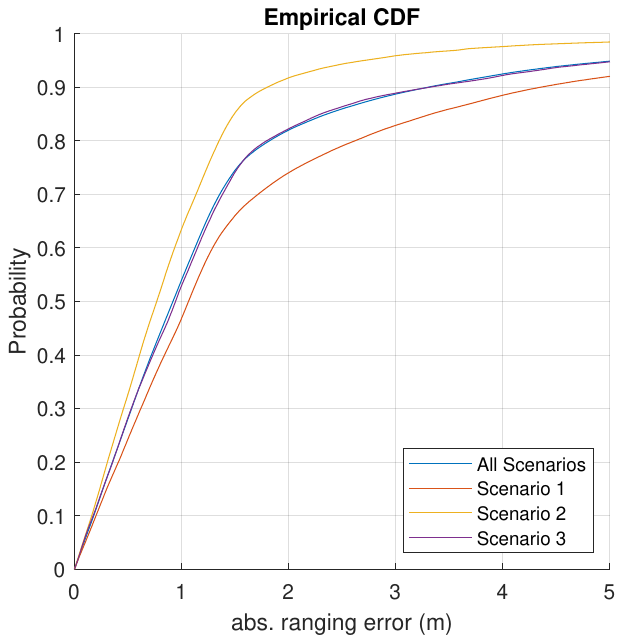}
    \includegraphics[trim={5.116cm, 9.38cm, 5.625cm, 9.703cm},clip,width=0.44\linewidth]{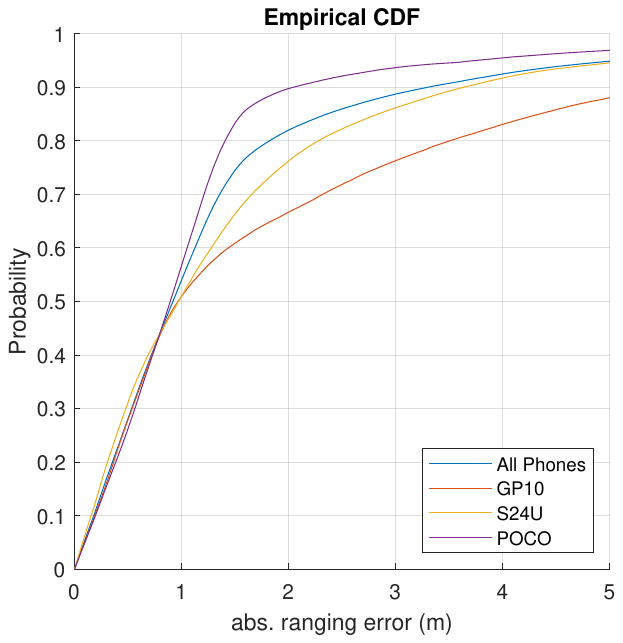}
    \caption{1D ranging CDF by scenario (left) and by smartphone (right).}
    \label{tab:results1d}
\end{figure}

For 1D ranging, the mean absolute ranging error is \SI{1.52}{\meter} with a standard deviation of \SI{3.17}{\meter} and a maximum error of \SI{300.84}{\meter}. Fig.~\ref{tab:results1d} as CDF plots presents the absolute ranging errors for all samples and separated by scenario and phone. 

\begin{figure}[!hbt]
    \centering
    \includegraphics[trim={5.116cm, 9.38cm, 5.625cm, 9.703cm},clip,width=0.44\linewidth]{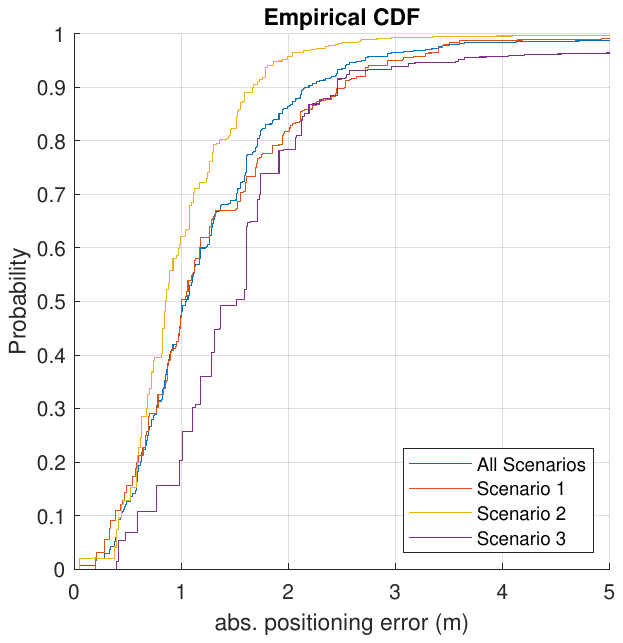}
    \includegraphics[trim={5.116cm, 9.38cm, 5.625cm, 9.703cm},clip,width=0.44\linewidth]{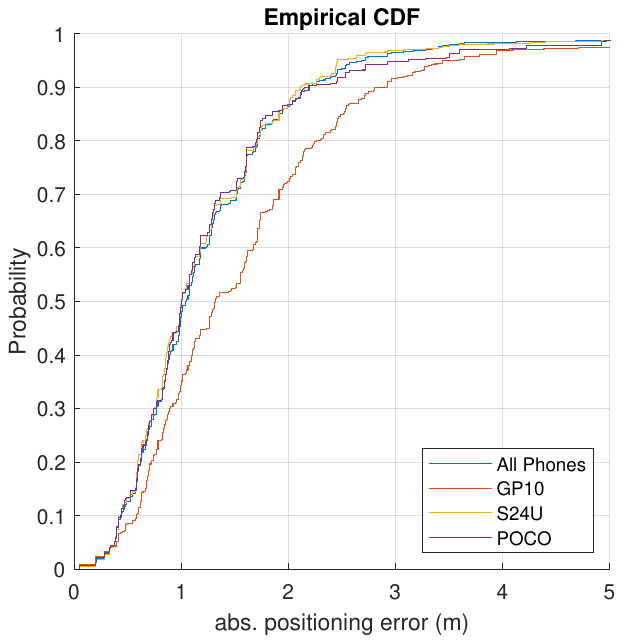}
    \caption{3D positioning CDF by scenario (left) and by smartphone (right).}
    \label{tab:results3d}
\end{figure}

For 3D positioning, the mean positioning error is \SI{1.29}{\meter} with a standard deviation of \SI{1.30}{\meter} and a maximum error of \SI{54.31}{\meter}. Fig.~\ref{tab:results3d} as CDF plots presents the absolute positioning errors for all samples and separated by scenario and phone.

The CDF plots show that the performance depends on the scenario and the device used to collect the dataset. 
Scenario 1 struggles in 1D raging with the long narrow corridor while Scenario 3 deals with a sparse grid in the training set for positioning. 
While \texttt{S24U} shows only medium ranging performance, its  measurements may enable the application of calibration methods that can improve positioning. This advantage is not possible to the same extent with \texttt{GP10}, whose poorer performance is likely linked to less stable measurements. In contrast, \texttt{POCO}  stands out in both ranging and positioning. 


\section{Discussion and Conclusions}

This paper introduces the UVIndoorLoc-RTT\&RSSI dataset. Moreover, we describe the protocols for extending the dataset in new scenarios and setups, as well as to collect datasets with other technologies. The baseline results evidence the potential of Multi-device and Multi-Scenarios datasets for next-gen positioning based on Wi-Fi. The combination of device and end-user application has proven fundamental, as the results show that a phone with only medium ranging accuracy can still perform well in positioning.

As further work, we will explore \ac{rtt}-\ac{rssi} ranging calibration, trilateration and fingerprinting, device diversity mitigation, and  \ac{nlos} detection. It also enables temporal tracking and uncertainty-aware positioning, contributing to improved accuracy, robustness and generalization in indoor localization.

\section*{Data Usage and Reproducibility}
\emph{UVIndoorLoc-RTT\&RSSI v01} dataset, and the package to reproduce the results presented in this paper, with raw data and baselines, are published in~\cite{dataset_zenodo}.

\section*{AI Disclosure}
%
During the preparation of this work, the authors used ChatGPT and Grammarly for the execution of
the following tasks: Paraphrase and reword, Grammar and spelling check. After using these tools, the
authors reviewed and edited the content as needed. The authors assume complete responsibility for the
content of the publication.

\begin{acronym}
  \acro{1nn}[$1$--NN]{$1$--Nearest Neighbor}
    \acro{ap}[AP]{Access Point}
  \acro{knn}[$k$--NN]{$k$--Nearest Neighbor}
  \acro{wknn}[w$k$--NN]{weighted $k$--Nearest Neighbor}
  \acro{sti}[STI]{Signal Tendency Index}
  \acro{ips}[IPS]{Indoor Positioning System}
  \acrodefplural{ips}[IPSs]{Indoor Positioning Systems}
  \acro{rss}[RSS]{Received Signal Strength}
  \acro{rssi}[RSSI]{Received Signal Strength Indicator}
  \acro{bs}[bs]{base stations}
  \acro{ldpl}[LDPL]{Log Distance Path Loss}
  \acro{ble}[BLE]{Bluetooth Low Energy}
  \acro{ipin}[IPIN]{Int. Conf. on Indoor Positioning and Indoor Navigation}
  \acro{ip}[IP]{Indoor Positioning }
  \acro{ml}[ML]{Machine Learning}
  \acro{lbs}[LBS]{Location Based Services} 
  \acro{init}[INIT]{Institute of New Imaging Technologies}  
  \acro{uci}[UCI]{University of California, Irvine}  
  \acro{prisma}[PRISMA]{Preferred Reporting Items for Systematic reviews and Meta-Analyses}  
  \acro{rf}[RF]{Radio Frequency}  
  \acro{gps}[GPS]{Global Positioning System}
  \acro{mlp}[MLP]{Multilayer Perceptron}
  \acro{rtt}[RTT]{Round Trip Time}
  \acro{ftm}[FTM]{Fine Time Measurements}
  \acro{los}[LoS]{Line-of-Sight}
  \acro{nlos}[NLoS]{Non Line-of-Sight}
  \end{acronym}
\renewcommand*{\bibfont}{\footnotesize}
\renewcommand*{\UrlFont}{\rmfamily}
\printbibliography
    
\balance

\end{document}